\documentclass[12pt,american,preprint, aps,nofootinbib]{revtex4-1}
\usepackage[T1]{fontenc}
\usepackage[utf8]{inputenc}
\usepackage{babel}
\usepackage{amsmath}
\usepackage{amssymb}
\usepackage{esint}
\usepackage[pdfusetitle,
 bookmarks=true,bookmarksnumbered=false,bookmarksopen=false,
 breaklinks=false,pdfborder={0 0 1},backref=false,colorlinks=false]
 {hyperref}

\makeatletter
\usepackage{amsmath,amssymb,mathtools}
\newcommand{\AdS}{\mathrm{AdS}}

\makeatother

\begin{document}
\title{BMS Charges from the $\AdS_{4}$ Boundary Stress Tensor}
\author{David A. Lowe}
\author{Yiru Wang}
\author{Juanyi Yang}
\affiliation{Department of Physics, Brown University, Providence, RI 02912, USA}
\begin{abstract}
We reconstruct regular gravitational wave packets from the boundary
stress tensor of four-dimensional anti-de Sitter space ($\AdS_{4}$)
and compute their Bondi--Metzner--Sachs (BMS) charges throughout
the first outgoing pulse in the flat-space limit. The boundary energy
density determines the electric shear, and the transverse momentum
determines the magnetic news. A magnetic quadrupole carries a nonzero
superrotation charge for a smooth generator at the center of the pulse,
where the shear vanishes. For electric quadrupoles with displacement
memory, we vary the boundary stress in a frequency interval that shrinks
toward zero. The resulting families have the same limiting waveform,
memory, and radiated energy, yet give different finite superboost
charges at the same retarded time in the same Bondi frame and charge
prescription. At finite AdS radius the averaged null energy of a nonzero
regular packet in Einstein gravity vanishes at first order in its
amplitude and is positive at second order on every complete boundary
null line. The regular packets thus pass a necessary test for physical
states of the dual conformal field theory.
\end{abstract}
\maketitle

\section{Introduction}

We ask which Bondi--Metzner--Sachs (BMS) charges at future null
infinity can be read from the boundary stress tensor of four-dimensional
anti-de Sitter space ($\AdS_{4}$). Our earlier work reconstructed
normalizable linearized gravitational perturbations from that stress
tensor with the boundary metric held fixed \citep{earlier,recon}.
Extracting a charge requires a family of boundary stresses whose outgoing
wave survives as the AdS radius $L$ grows. At future null infinity
$\mathcal{I}^{+}$, a cut is a two-dimensional surface that meets
each null generator once. We use the spheres $S_{u}$ of constant
retarded time $u$ in a fixed Bondi frame and follow the charge from
one sphere to the next as the wave passes.

The flat limit of the gravitational surface charge algebra gives supertranslations
and super-Lorentz transformations \citep{lambda}. Earlier work also
recovered radiative data and celestial currents from AdS boundary
tensors \citep{radiation} and derived the gravitational flux balance
laws from boundary Ward identities \citep{carroll}. Here we prescribe
the stress on the round boundary cylinder and require a regular center.
These conditions select standing waves. By increasing the radial overtone
number with $L$, we keep a band of physical frequencies fixed and
isolate the first outgoing wave before an AdS reflection returns.

For each radiative harmonic of degree $\ell\geq2$, we express the
linear charges on $S_{u}$ in terms of the boundary density and transverse
momentum when the early Coulomb field vanishes. We use the smooth
generalized BMS algebra, whose angular generators are smooth vector
fields on the sphere \citep{cl,cfr,cp}. On the round sphere a divergence-free
vector field generates a superrotation and a gradient generates a
superboost in the terminology of Compère, Fiorucci and Ruzziconi \citep{cfr}.
For a magnetic quadrupole, the superrotation charge is nonzero at
the center of the pulse even though the shear vanishes there. We verify
the charge independently by extracting it from the reconstructed metric
at finite radius.

With displacement memory, a further question is whether the limiting
waveform determines the superboost charge on a single cut. Lowe and
Yang obtained electric quadrupole memory in a scalar scattering problem
and exhibited boundary preparations that leave the first outgoing
waveform unchanged \citep{memory}. For regular vacuum quadrupoles
we vary the boundary stress only in a band of frequencies that shrinks
to zero. We obtain the same limiting shear, memory and radiated energy,
while the limiting charge on $S_{0}$ shifts by the finite amount
calculated in Eq.~\eqref{eq:tunedcharge}. The charge prescription,
the Bondi frame and the choice of early data for each regulated packet
are common to the two families.

We also test whether the stresses used to prepare these waves meet
a necessary condition for physical states in a unitary conformal field
theory (CFT). The averaged null energy condition (ANEC) requires a
nonnegative integral of the null energy along each complete null line
in a flat boundary frame \citep{anec,cylanec}. Appendices~\ref{app:exterior}
and~\ref{app:shock} give examples of its violation for exterior
multipoles singular at the center and for the impulsive Lowe--Ramirez
solution \citep{lr}. For the regular packets in Einstein gravity
the linear integral vanishes on every line and the first nonzero contribution
is positive at second order.

\section{Cylinder data and the order of limits\label{sec:cylinder}}

To assign a Bondi charge to the boundary data, we first identify which
time on the AdS cylinder corresponds to an outgoing ray of retarded
time $u$. Let $t$ and $r$ be dimensionless global time and radius,
and let $x^{A}$ be angular coordinates on the unit sphere with round
metric $q_{AB}$. The bulk line element $ds^{2}$ and the boundary
cylinder line element $ds^{2}_{(0)}$ are 
\begin{equation}
ds^{2}=L^{2}\left[-(1+r^{2})dt^{2}+\frac{dr^{2}}{1+r^{2}}+r^{2}q_{AB}dx^{A}dx^{B}\right],\qquad ds^{2}_{(0)}=-dt^{2}+q_{AB}dx^{A}dx^{B}.
\end{equation}
 We vary $L$ with the boundary metric and Newton's constant $G$
fixed. Boundary indices $i,j$ run over $t$ and the two angular coordinates.
Let $g_{(3)ij}$ denote the third-order Fefferman--Graham coefficient
of the dimensionless metric inside the conformal factor. We write
$\tau_{ij}=\delta g_{(3)ij}$ for its linear variation. In Einstein
gravity the corresponding change in the expectation value of the physical
boundary stress tensor $T_{ij}$ is $\delta\langle T_{ij}\rangle=3L^{2}\tau_{ij}/(16\pi G)$
\citep{dhss,recon}. All scalings of the stress below refer to $\tau_{ij}$.
In physical coordinates $T=Lt$, $R=Lr$, an outgoing radial ray has
constant retarded time $u=L(t-\arctan r)$ and reaches the cylinder
at the time $t_{L}$ given by 
\begin{equation}
t_{L}=\frac{\pi}{2}+\frac{u}{L}.\label{eq:strip}
\end{equation}
 First take $L\to\infty$ at fixed $T$ and $R$. The retarded time
becomes $u=T-R$. We then send $R\to\infty$ at fixed $u$ to reach
future null infinity. This order of limits selects the first outgoing
passage. A reflected wave returns to the central region after a physical
time of order $L$.

We resolve the boundary stress into angular harmonics. We raise angular
indices with $q^{AB}$, the inverse of $q_{AB}$. Let $D_{A}$, $\epsilon_{AB}$
and $d\Omega$ be the covariant derivative, area form and area measure
on the unit sphere, and write $D^{2}=D^{A}D_{A}$. Choose a real scalar
spherical harmonic $Y=Y_{\ell m}$ of degree $\ell$ and order $m$,
normalized by $\int_{S^{2}}Y^{2}\,d\Omega=1$, and set $\lambda=\ell(\ell+1)$.
The gradient and divergence-free vector harmonics are $U_{A}$ and
$V_{A}$, and the electric and magnetic trace-free tensor harmonics
are $H_{AB}$ and $S_{AB}$, respectively. They are given by 
\begin{equation}
H_{AB}=D_{A}D_{B}Y+\frac{\lambda}{2}q_{AB}Y,\quad U_{A}=\frac{D_{A}Y}{\sqrt{\lambda}},\quad V_{A}=\frac{\epsilon_{A}{}^{B}D_{B}Y}{\sqrt{\lambda}},\quad S_{AB}=D_{A}V_{B}+D_{B}V_{A}.\label{eq:harm}
\end{equation}
 For each $\ell\geq2$ only two time-dependent coefficients are independent.
We take them to be the density amplitude $a(t)$ and the transverse
momentum amplitude $b(t)$. Conservation and tracelessness fix the
remaining components. With a dot denoting a $t$ derivative, we obtain
\begin{align}
\tau_{tt} & =aY, & \tau_{tA} & =-\frac{\dot{a}}{\lambda}D_{A}Y+bV_{A},\nonumber \\
\tau_{AB} & =\frac{a}{2}q_{AB}Y+\frac{a+2\ddot{a}/\lambda}{\lambda-2}H_{AB}-\frac{\dot{b}}{\lambda-2}S_{AB}.\label{eq:ward}
\end{align}
 The divergences $D^{B}H_{AB}=-(\lambda-2)D_{A}Y/2$ and $D^{B}S_{AB}=-(\lambda-2)V_{A}$
give conservation in \eqref{eq:ward} for arbitrary $a$ and $b$.
Regularity at the AdS center selects the discrete frequencies used
for the wave packets in Sec.~\ref{sec:packets}.

In Bondi coordinates $(u,R,x^{A})$, $R$ is the area radius and $g_{AB}$
is the metric induced on a sphere of fixed $u$ and $R$. The shear
$C_{AB}$ is the trace-free coefficient of $R$ in $g_{AB}=R^{2}q_{AB}+RC_{AB}+O(1)$,
and the news tensor is $N_{AB}=\partial_{u}C_{AB}$. We define the
mass aspect $m$ by $g_{uu}=-1+2m/R+O(R^{-2})$ and the linear angular-momentum
aspect $N_{A}$ by $g_{uA}=D^{B}C_{AB}/2+2N_{A}/(3R)+O(R^{-2})$.

Let $\mathrm{Vect}(S^{2})$ be the Lie algebra of smooth sphere vector
fields $Z^{A}$, and $\mathfrak{s}$ the abelian ideal of supertranslations.
Their semidirect sum $\mathrm{Vect}(S^{2})\ltimes\mathfrak{s}$ is
the smooth generalized BMS algebra. On the round sphere a smooth function
$f$ specifies a supertranslation, and the mixed bracket is $[Z,f]=Z^{A}D_{A}f-\tfrac{1}{2}fD_{A}Z^{A}$
\citep{cfr,cl}. We write $Q[f,Z]$ for the charge on $S_{u}$ and
call its super-Lorentz component $Q[0,Z]$ the angular charge. In
the prescription of Compère, Fiorucci and Ruzziconi \citep{cfr},
the angular charge uses the corrected aspect $\widehat{N}_{A}$, which
at linear order is $N_{A}-u\partial_{u}N_{A}$. In this prescription
the full charge is 
\begin{equation}
Q[f,Z]=\frac{1}{4\pi G}\int_{S^{2}}fm\,d\Omega+\frac{1}{8\pi G}\int_{S^{2}}Z^{A}\widehat{N}_{A}\,d\Omega.\label{eq:charge}
\end{equation}
 Let $W_{A}=D^{B}C_{AB}$ be the divergence of the shear and $K_{A}[C]$
its contribution to the evolution of $N_{A}$. Linearizing Eqs.~(2.6),
(2.7), (5.49) and (5.52) of Ref.~\citep{cfr} about Minkowski space
gives 
\begin{align}
\partial_{u}m & =\tfrac{1}{4}D^{A}D^{B}\partial_{u}C_{AB}, & \partial_{u}N_{A} & =D_{A}m+K_{A}[C],\nonumber \\
K_{A}[C] & =\tfrac{1}{4}(D_{B}D_{A}W^{B}-D^{2}W_{A}), & W_{A} & =D^{B}C_{AB},\nonumber \\
\widehat{N}_{A} & =N_{A}-u\big(D_{A}m+K_{A}[C]\big).\label{eq:balance}
\end{align}
 The angular aspects $N_{A}$ and $\widehat{N}_{A}$ coincide at $u=0$.
The six smooth conformal Killing fields generate the ordinary Lorentz
subgroup. A general smooth $Z^{A}$ changes the leading sphere metric,
and a canonical action of the full angular algebra requires a phase
space that allows these variations \citep{fps,cp}. In the presence
of shear the angular charge also depends on the prescription used
to define it. For the regular packets we use Eq.~\eqref{eq:charge},
take the time origin from the central flat patch and set the early
shear to zero at fixed positive frequency cutoff. With these choices,
Eq.~\eqref{eq:strip} identifies the cylinder time at which to evaluate
the boundary data for each sphere $S_{u}$ on the first outgoing passage.

\section{Regular wave packets\label{sec:packets}}

We now compute the shear and Bondi charges on the first outgoing passage
of a wave that is regular at the center of AdS. With the boundary
metric fixed, we specify the wave by the amplitudes of its normal
modes in the boundary stress tensor. Let $n=0,1,\ldots$ label the
radial overtone and $p=S,V$ the scalar (electric) or vector (magnetic)
sector. The dimensionless normal frequencies are $\omega_{S,n}=2n+\ell+1$
and $\omega_{V,n}=2n+\ell+2$ \citep{ki,recon}. The physical frequencies
are $k_{p,n}=\omega_{p,n}/L$. We write $k_{n}$ and $\omega_{n}$
when the sector is understood. Keeping $k_{n}$ in a fixed band $0<k_{\min}<k_{n}<k_{\max}$
requires progressively higher overtones as $L$ grows. The spacing
in physical frequency is $\Delta k=2/L$. For smooth complex profiles
$B_{S}(k)$ and $B_{V}(k)$ with compact support in this band, choose
the positive-frequency coefficients $a_{n,L}$ and $b_{n,L}$ of the
boundary stresses in Eq.~\eqref{eq:ward} to be 
\begin{equation}
a_{n,L}=(-1)^{n}\frac{\Delta k}{L}B_{S}(k_{n}),\qquad b_{n,L}=(-1)^{n}k_{n}\Delta k\,B_{V}(k_{n}).\label{eq:regsource}
\end{equation}
 We multiply each coefficient by $e^{-i\omega_{n}t}$, sum over the
band and add the complex conjugate to obtain a real stress. At each
$L$, the Fourier coefficients in Eq.~\eqref{eq:regsource} specify
a finite sum of globally regular modes.

\subsection{From radial overtones to the outgoing shear}

To obtain the shear at future null infinity, we take the flat limit
of the standing waves and isolate their outgoing part. The boundary
stress fixes the normalization in this calculation. Let $s=\arctan r$,
$\alpha=\ell+1/2$, $c_{S}=6/[\lambda(\lambda-2)]$ and $c_{V}=-3/(\lambda-2)$.
Let $\Phi^{(1)}_{Sn}$ and $\Phi^{(1)}_{Vn}$ denote the dimensionless
radial master fields for unit density and unit transverse momentum,
respectively. In terms of the Jacobi polynomial $P^{(\alpha,\beta)}_{n}$
of degree $n$ and parameters $\alpha,\beta$, Eq.~(30) of Ref.~\citep{recon}
gives 
\begin{align}
\Phi^{(1)}_{Sn} & =c_{S}(\sin s)^{\ell+1}\frac{P^{(\alpha,-1/2)}_{n}(\cos2s)}{P^{(\alpha,-1/2)}_{n}(-1)},\nonumber \\
\Phi^{(1)}_{Vn} & =c_{V}(\sin s)^{\ell+1}\cos s\,\frac{P^{(\alpha,1/2)}_{n}(\cos2s)}{P^{(\alpha,1/2)}_{n}(-1)}.\label{eq:jacobi}
\end{align}
 At $r=R/L$ with $R$ fixed, $\cos2s\to+1$. Let $J_{\alpha}$ be
the Bessel function of the first kind. For the numerator we use the
Mehler--Heine formula at fixed argument $z$, $n^{-\alpha}P^{(\alpha,\beta)}_{n}(\cos(z/n))\to(z/2)^{-\alpha}J_{\alpha}(z)$.
For the denominator, the gamma function $\Gamma$ gives $P^{(\alpha,\beta)}_{n}(-1)=(-1)^{n}\Gamma(n+\beta+1)/[\Gamma(n+1)\Gamma(\beta+1)]$
\citep{dlmf}. With $j_{\ell}$ the spherical Bessel function and
$\mathcal{J}_{\ell}(z)=zj_{\ell}(z)$, we find 
\begin{equation}
(-1)^{n}\Phi^{(1)}_{Sn}\longrightarrow c_{S}\mathcal{J}_{\ell}(k_{n}R),\qquad(-1)^{n}k_{n}L\Phi^{(1)}_{Vn}\longrightarrow c_{V}\mathcal{J}_{\ell}(k_{n}R).\label{eq:radial}
\end{equation}
 The differences vanish uniformly on compact sets in $R$ and throughout
the frequency band. The convergence also holds after any fixed number
of $R$ derivatives. Summing the radial modes with the boundary coefficients
in Eq.~\eqref{eq:regsource} gives the dimensionless field $\Phi_{p}$.
The physical field is $\psi_{p}=L\Phi_{p}$. At fixed $T$ and $R$
its limit is given by the following integral, with c.c. denoting the
complex conjugate, 
\begin{equation}
\psi_{p}(T,R)=c_{p}\int^{k_{\max}}_{k_{\min}}B_{p}(k)\mathcal{J}_{\ell}(kR)e^{-ikT}\,dk+\text{c.c.},\qquad p=S,V.\label{eq:packet}
\end{equation}
 The behavior of $j_{\ell}$ at the origin makes the limiting field
regular at the center. Near future null infinity we have $\mathcal{J}_{\ell}(kR)=\sin(kR-\pi\ell/2)+O(R^{-1})$
at fixed $u$. The incoming part has phase $-k(u+2R)$ and repeated
integration by parts in $k$ makes it decay faster than any power
of $R$. Denote the leading outgoing field in sector $p$ by $F_{p}(u)$.
It is 
\begin{equation}
F_{p}(u)=\frac{c_{p}e^{-i\pi\ell/2}}{2i}\int B_{p}(k)e^{-iku}\,dk+\text{c.c.}\label{eq:F}
\end{equation}
 Equation~\eqref{eq:F} also determines which outgoing waves can
be obtained in the flat limit. Fix a harmonic $(\ell,m)$ with $\ell\geq2$
and a parity $p=S,V$. As the Bondi-gauge calculation below shows,
$F_{p}$ is the corresponding shear coefficient, so $N_{p}=\partial_{u}F_{p}$
is the corresponding coefficient of the Bondi news. With the Fourier
convention $\widetilde{N}_{p}(k)=\int_{\mathbb{R}}du\,e^{iku}N_{p}(u)$,
Eq.~\eqref{eq:F} gives 
\[
\widetilde{N}_{p}(k)=-\pi c_{p}e^{-i\pi\ell/2}\,kB_{p}(k),\qquad k>0.
\]
 Since $c_{p}$ is nonzero in both sectors, we can solve for $B_{p}$
for any smooth news spectrum of compact support away from $k=0$.
Reality fixes the negative-frequency part. Sampling $B_{p}$ on the
AdS grid in Eq.~\eqref{eq:regsource}, with spacing $2/L$, gives
the prescribed outgoing profile on the first passage in the flat limit.
Regularity at the center then fixes the incoming wave in the packet's
past.

These outgoing profiles are dense in the space of linearized Bondi
news with finite radiated energy. To see this, expand the news $N_{AB}=\partial_{u}C_{AB}$
in the electric and magnetic tensor harmonics of Eq.~\eqref{eq:harm}.
Together they form a complete angular basis for symmetric trace-free
tensors on the sphere \citep{thorne}. For any finite angular truncation,
each positive-frequency coefficient can be approximated in $L^{2}(0,\infty)$
by smooth functions supported in bands $k_{\min}<k<k_{\max}$. By
Plancherel's theorem the error can thus be made arbitrarily small
in the Bondi flux norm, whose square is $(32\pi G)^{-1}\int_{\mathbb{R}}du\int_{S^{2}}d\Omega\,N_{AB}N^{AB}$.
This completeness statement applies after taking the flat limit on
the first outgoing passage. At finite $L$ the standing waves recur.

As a check at a fixed physical radius, set $\ell=2$, $R=2$, $T=0.75$
in fixed length units, and take $B_{p}(k)=\exp[-1/(1-(2k-3)^{2})]$
on $1<k<2$, zero elsewhere. At $L=80,160,320$, the finite sums in
\eqref{eq:jacobi} differ from the limiting integral \eqref{eq:packet}
by relative errors in magnitude of $5.06\times10^{-4}$, $1.26\times10^{-4}$
and $3.15\times10^{-5}$ in the scalar sector. The vector errors are
$2.75\times10^{-4}$, $6.94\times10^{-5}$ and $1.73\times10^{-5}$.
The convergence in both sectors checks the factors of $L$ and $k_{n}$
in the mode normalization.

To identify the shear in Bondi gauge, write $\psi=\psi_{p}$ and $F=F_{p}$
for either sector and expand the outgoing field as $F(u)+F_{1}(u)/R+F_{2}(u)/R^{2}+\cdots$.
The flat radial equation gives $\partial_{u}F_{1}=\lambda F/2$ and
$\partial_{u}F_{2}=(\lambda-2)F_{1}/4$. Let $h_{\mu\nu}$ denote
the linear metric perturbation. For a vector mode its components in
retarded coordinates are $h_{RA}=\partial_{R}(R\psi)V_{A}$ and $h_{uA}=[\partial_{R}(R\psi)-R\partial_{u}\psi]V_{A}$,
where $\partial_{R}$ holds $u$ fixed. An infinitesimal angular coordinate
shift generated by $\xi^{A}=(F/R-F_{2}/(3R^{3}))V^{A}+O(R^{-4})$
removes $h_{RA}$. The angular and mixed components then give $C_{AB}=FS_{AB}$
and $N_{A}=-(\lambda-2)F_{1}V_{A}/2$.

For a scalar mode the untransformed angular trace coefficient is $\lambda\psi/(2R)+\partial_{R}\psi-\partial_{u}\psi$.
With the early Bondi frame fixed, the radial gauge conditions give
$\xi^{u}=-FY/2+O(R^{-2})$, $\xi^{A}=FD^{A}Y/(2R)+O(R^{-3})$ and
$\xi^{R}=(R\partial_{u}F/2+\lambda F/4)Y+O(R^{-1})$. The trace-free
angular metric now gives $C_{AB}=FH_{AB}$. Taking zero early mass
and integrating the first equation in \eqref{eq:balance} yields $m=\lambda(\lambda-2)FY/8$.
In the fixed Bondi frame the outgoing scalar and vector amplitudes
give the coefficients of the electric and magnetic shear, respectively.

\subsection{Charges directly from cylinder profiles}

We now express the supertranslation and angular charges of the wave
in terms of the density and transverse momentum on the cylinder. For
the stress in Eq.~\eqref{eq:regsource}, define the limiting density
$d(u)=\lim_{L\to\infty}La(t_{L})$ and transverse momentum $v(u)=\lim_{L\to\infty}b(t_{L})$,
taking both limits at fixed $u$. Evaluating the mode at cylinder
time $t_{L}$ supplies a phase $e^{-i\pi n}$, which cancels the $(-1)^{n}$
in the boundary coefficients. Comparing the remaining phases with
\eqref{eq:F} gives 
\begin{equation}
F_{S}=\frac{3}{\lambda(\lambda-2)}d,\qquad\partial_{u}F_{V}=-\frac{3}{2(\lambda-2)}v,\qquad C_{AB}=F_{S}H_{AB}+F_{V}S_{AB}.\label{eq:regmap}
\end{equation}
 The boundary density determines the electric shear and the transverse
current determines the magnetic news. In particular the scalar packet
has mass aspect $m=3dY/8$ on its first outgoing passage.

To integrate the balance laws, write $Ih(u)=\int^{u}_{-\infty}h(s)\,ds$
for a time primitive and $I^{2}h=I(Ih)$ for its iterate. The frequency
gap ensures that these time integrals, like the waveforms, decrease
rapidly at both ends of the pulse. We set the early Coulomb field
to zero. From Eq.~\eqref{eq:harm}, $K_{A}[C]$ vanishes for the
electric shear $C_{AB}=F_{S}H_{AB}$ and equals $-\lambda(\lambda-2)F_{V}V_{A}/4$
for the magnetic shear $C_{AB}=F_{V}S_{AB}$. Using \eqref{eq:regmap}
in \eqref{eq:balance} and pairing the result in Eq.~\eqref{eq:charge}
with $Y$, $U^{A}$ and $V^{A}$ gives the supertranslation, superboost
and superrotation charges, respectively, 
\begin{align}
Q[Y,0] & =\frac{3}{32\pi G}d(u),\nonumber \\
Q[0,U] & =\frac{3\sqrt{\lambda}}{64\pi G}\,[Id(u)-ud(u)],\nonumber \\
Q[0,V] & =\frac{3\lambda}{64\pi G}\,[I^{2}v(u)-uIv(u)].\label{eq:regcharges}
\end{align}
 We write $Q_{U}(u)=Q[0,U](u)$ and $Q_{V}(u)=Q[0,V](u)$ for the
electric and magnetic angular charges, respectively. These formulas
hold for each $\ell\geq2$. By orthogonality they give the charge
for a smooth smearing by superposition. An independent initial mass
or other Coulomb field would add a homogeneous solution of Eq.~\eqref{eq:balance}.

Consider a purely magnetic packet, $a=0$. Choose a real smooth profile
$A(k)$ of integral $\int A\,dk=1$ supported inside the positive-frequency
band, and define $w(u)=\int A(k)\cos(ku)\,dk$. In \eqref{eq:regsource}
take $B_{V}(k)=-J_{0}ke^{i\pi(\ell+2)/2}A(k)/2$, where $J_{0}$ has
dimensions of length squared. Primes on $w$ denote derivatives with
respect to $u$. The boundary current is then $v=J_{0}w''$, the magnetic
shear coefficient is $F_{V}=-3J_{0}w'/[2(\lambda-2)]$, and the angular
charge becomes 
\begin{equation}
Q[0,V](u)=\frac{3\lambda J_{0}}{64\pi G}\,[w(u)-uw'(u)].\label{eq:worked}
\end{equation}
 For the quadrupole we find $Q[0,V](0)=9J_{0}/(32\pi G)$ even though
the shear vanishes there, since $w$ is even. The angular moment records
the preceding evolution of the shear. Both the shear and the angular
charge decay at early and late times. Every supertranslation moment
of the magnetic packet vanishes to linear order. For an electric packet
we can choose $d=\mu_{0}w$, with $\mu_{0}$ of dimension length,
and obtain $Q[Y,0](0)=3\mu_{0}/(32\pi G)$. These charges obey the
linear balance laws. In Sec.~\ref{sec:massenergy} we compute the
energy of each quadrupole at second order. The cylinder density at
$t_{L}$ fixes the linear supertranslation charge at $u$, while the
angular charges also depend on the preceding history of the boundary
stress.

\subsection{Magnetic quadrupole from the finite-radius metric\label{sec:tubes}}

We check the magnetic quadrupole charge in Eq.~\eqref{eq:worked}
directly against the AdS metric at finite radius. We read the shear
from $g_{AB}$ and use it together with $g_{uA}$ to extract the angular
aspect. With $x=L\arctan(R/L)$ and $u=T-x$, spheres at different
radii but the same $u$ lie on an outgoing null surface that reaches
the cylinder at time $t_{L}$. For this radial calculation we write
$p=1/R$, $\eta=L^{-2}$ and $f_{L}=1+R^{2}/L^{2}$. In this channel
$k_{n}=(2n+4)/L$.

At each normal frequency $k=k_{n}$, the regular quadrupole has a
trigonometric form. Acting on $\sin(kx)$ with $(\partial_{x}-2p)(\partial_{x}-p)$
gives $(\eta-k^{2}+3p^{2})\sin(kx)-3kp\cos(kx)$, which vanishes as
$R^{3}$ at the center. Its $1/R$ coefficient at the AdS boundary
is $(-1)^{n}kL^{2}(k^{2}-4\eta)$. Matching this coefficient to Eq.~\eqref{eq:jacobi}
with $c_{V}=-3/4$ fixes the mode weight $s_{n}(u)$. Writing $P_{k}$
for the outgoing radial polynomial, $E_{k}$ for the incoming phase
and an overbar for complex conjugation, we obtain the exact physical
master field 
\begin{align}
\psi & =2\,\mathrm{Re}\sum_{n}s_{n}(u)\,[P_{k}(p)+E_{k}(p)\overline{P_{k}(p)}],\qquad s_{n}(u)=\frac{c_{V}\Delta k\,B_{V}(k)e^{-iku}}{k^{2}-4\eta},\nonumber \\
P_{k}(p) & =\frac{i}{2}(k^{2}-\eta)-\frac{3k}{2}p-\frac{3i}{2}p^{2},\qquad E_{k}(p)=e^{-2ikx},\qquad k=k_{n}.\label{eq:tubemaster}
\end{align}
 The two terms in each summand give the outgoing and incoming waves
at finite radius.

In the outgoing coordinates the odd-parity Regge--Wheeler solution
has $h_{RA}=\partial_{R}(R\psi)V_{A}$ and $h_{uA}=[f_{L}\partial_{R}(R\psi)-R\partial_{u}\psi]V_{A}$,
with radial derivatives at fixed $u$. We add the Lie derivative along
$\xi^{A}=\beta V^{A}$ to set $h_{RA}=0$. Fixing the angular coordinates
at the boundary $p=0$ imposes $\beta(0,u)=0$. We denote the transformed
metric perturbation by $h^{B}_{\mu\nu}$ and the coefficient of $V_{A}$
in $h^{B}_{uA}$ by $H_{R}$. The angular shift and metric components
are 
\begin{align}
\beta(p,u) & =-p\psi(p,u)+2\int^{p}_{0}\psi(p',u)\,dp',\nonumber \\
h^{B}_{AB} & =R^{2}\beta S_{AB},\qquad h^{B}_{uA}=H_{R}V_{A},\nonumber \\
H_{R} & =f_{L}\partial_{R}(R\psi)-R\partial_{u}\psi+R^{2}\partial_{u}\beta.\label{eq:tubemetric}
\end{align}
 The integrand $E_{k}\overline{P_{k}}$ has antiderivative $E_{k}(p)(p^{2}+\eta)(-k/4+ip/2)$.
Since $E_{k}(0)=1$, the lower endpoint of the integral contributes
to the angular shift even at radii well inside AdS.

On the sphere of observation radius $R$, put $C_{R}=R\beta$, so
that $h^{B}_{AB}=RC_{R}S_{AB}$. Define $N_{R}$ and $Q_{R,L}$ by
extracting the magnetic angular aspect and its charge at finite radius.
Using $D^{B}S_{AB}=-4V_{A}$ in the flat Bondi expansion gives 
\begin{equation}
N_{R}=\frac{3R}{2}(H_{R}+2C_{R}),\qquad8\pi GQ_{R,L}(u)=N_{R}+6uC_{R}.\label{eq:tubecharge}
\end{equation}
 In the limit these quantities give the magnetic angular aspect and
its charge at null infinity. The term $6uC_{R}$ comes from the shear-dependent
correction to the angular aspect in Eq.~\eqref{eq:balance}. An $R$-independent
angular shift would add an $R^{2}$ term to the angular metric, hence
the boundary condition in Eq.~\eqref{eq:tubemetric}.

For the quadrupole profile $B_{V}(k)=-J_{0}kA(k)/2$, the coefficients
$s_{n}(0)$ are real. Let $M_{L}$ denote the common spectral sum
in the outgoing metric, and $C_{{\rm in}}$, $H_{{\rm in}}$ and $\mathcal{E}_{{\rm in}}$
the incoming contributions to the shear coefficient, mixed metric
coefficient and normalized charge. At $u=0$, Eq.~\eqref{eq:tubemaster}
gives 
\begin{align}
M_{L} & =\sum_{n}\Delta k\,A(k_{n})\frac{k^{2}_{n}}{k^{2}_{n}-4/L^{2}},\nonumber \\
C_{R}(0) & =\frac{3J_{0}R}{8L^{2}}M_{L}+C_{{\rm in}},\qquad H_{R}(0)=\frac{3J_{0}}{2R}M_{L}+H_{{\rm in}},\nonumber \\
\frac{Q_{R,L}(0)}{9J_{0}/(32\pi G)} & =\left(1+\frac{R^{2}}{2L^{2}}\right)M_{L}+\mathcal{E}_{{\rm in}}.\label{eq:tuberatio}
\end{align}
 All three incoming terms contain the phase $E_{k}$ at the observation
radius. For a smooth profile supported inside $k_{\min}<k<k_{\max}$,
Poisson summation expresses these terms in terms of Fourier transforms
at $u+2x+j\pi L$, $j\in\mathbb{Z}$. In the first outgoing wave zone,
$k_{\min}R\to\infty$, $R/L\to0$, the nearest argument grows as $2R$
and the others at least as $L$. Repeated integration by parts gives
enough decay to overcome every power of $R$ in the charge. Since
$M_{L}\to\int A\,dk=1$, the shear at $u=0$ tends to zero and $Q_{V}(0)=9J_{0}/(32\pi G)$
follows directly from the metric. A tube held at $R/L=c>0$ would
retain the curvature factor $1+c^{2}/2$.

We evaluate Eq.~\eqref{eq:tubemetric} including the incoming wave,
with $J_{0}=1$ in fixed length units. For $A$ we use the smooth
bump on $1<k<2$ from the numerical check of Eq.~\eqref{eq:packet},
normalized to $\int A\,dk=1$. The measurement at $u=0.7$ also tests
the shear contribution to the charge, which vanishes at $u=0$ by
symmetry. 
\[
\begin{array}{rr|rr|rr}
L & R & C_{R}(0) & 8\pi GQ_{R,L}(0) & C_{R}(0.7) & 8\pi GQ_{R,L}(0.7)\\
\hline 6000 & 150 & 1.6720\times10^{-6} & 2.250753 & 0.488354 & 3.170941\\
24000 & 300 & 1.9564\times10^{-7} & 2.250176 & 0.488347 & 3.165279\\
96000 & 600 & 2.4414\times10^{-8} & 2.250044 & 0.488345 & 3.162503\\
\hline \multicolumn{2}{c|}{\text{flat prediction}} & 0 & 2.250000 & 0.488344 & 3.159775
\end{array}
\]
 The largest tube gives relative charge errors of $1.95\times10^{-5}$
at $u=0$ and $8.63\times10^{-4}$ at $u=0.7$. At $u=0.7$ the charge
retains the inverse-radius correction from the next angular metric
term. We can also extract the charge at $u=0$ from the mixed component
alone at two radii. Write $N_{A}=NV_{A}$ for the magnetic angular
aspect on this cut. The combination $(3R/7)[4H_{R}(0)-H_{2R}(0)]$
removes any residual frame term proportional to $R^{2}$ and extracts
$N$ from the term $2N/(3R)$ in $H_{R}(0)$. For $(L,R)=(512,128),(1024,192),(2048,320)$,
division by $9J_{0}/4$ gives $1.00000806$, $1.00000177$ and $1.00000045$,
respectively. The finite-radius metric thus recovers the superrotation
charge predicted by the boundary stress of the regular magnetic quadrupole.
The charge is nonzero at the center of the pulse, where the shear
vanishes, and returns to zero at late times.

\section{Zero frequency and memory\label{sec:memory}}

We construct regular AdS wave packets with displacement memory in
the flat limit and ask whether their limiting waveform determines
the superboost charge on a single cut. At fixed $L$, a static mode
with nonzero spatial momentum is evanescent, and its normalizable
branch grows with depth in a Poincaré patch \citep{recon}. We obtain
memory by including outgoing waves of progressively lower physical
frequency as $L$ increases. The displacement memory is measured by
the difference between the late and early shear. With the real unit-normalized
harmonics of Sec.~\ref{sec:cylinder}, the mass multipole is $m_{\ell m}(u)=\int_{S^{2}}Y_{\ell m}(x)m(u,x)\,d\Omega$,
where $x$ denotes a point on the sphere. Let $\Delta$ denote the
value at the later of two retarded times minus the value at the earlier
time. For an electric mode $C_{AB}=F_{S}H_{AB}$, the linear vacuum
constraint gives 
\begin{equation}
\Delta m_{\ell m}=\frac{\lambda(\lambda-2)}{8}\Delta F_{S}.\label{eq:mem}
\end{equation}
 Thus a change in electric shear for $\ell\geq2$ requires a change
in the corresponding mass multipole. The constraint leaves its initial
value free. The monopole and the quadratic energy flux enter the mass
balance separately.

First take the flat limit at fixed infrared frequency cutoff $\epsilon>0$.
Choose a smooth, compactly supported real even function $g(k)$ with
$g(0)=1$. Introduce a smooth even cutoff $h_{\epsilon}(k)=h(k/\epsilon)$,
where $0\leq h\leq1$, $h(x)=0$ for $|x|<1$ and $h(x)=1$ for $|x|>2$.
For a real amplitude $A_{0}$ with dimensions of length, take the
regulated electric shear coefficient to be 
\begin{equation}
F_{S,\epsilon}(u)=\frac{A_{0}}{\pi}\int^{\infty}_{0}g(k)h_{\epsilon}(k)\frac{\sin(ku)}{k}\,dk.\label{eq:soft}
\end{equation}
 At fixed $\epsilon>0$, Eq.~\eqref{eq:F} gives this waveform for
$B_{S}=-A_{0}e^{i\pi\ell/2}gh_{\epsilon}/(\pi c_{S}k)$. The spectrum
has compact support away from zero, so the shear tends to zero at
both early and late times. If we first remove the cutoff at fixed
$u$, the Dirichlet integral gives the asymptotic values $-A_{0}/2$
and $A_{0}/2$ for the limiting shear. Measuring the shear difference
between observation times $u=-U$ and $u=U$, with $U>0$, gives 
\begin{equation}
\lim_{U\to\infty}\lim_{\epsilon\to0}[F_{S,\epsilon}(U)-F_{S,\epsilon}(-U)]=A_{0},\qquad\lim_{\epsilon\to0}\lim_{U\to\infty}[F_{S,\epsilon}(U)-F_{S,\epsilon}(-U)]=0.\label{eq:order}
\end{equation}
 The first limit gives $\Delta m_{\ell m}=\lambda(\lambda-2)A_{0}/8$.
The news spectrum is proportional to $gh_{\epsilon}$. The squared
flux norm of the difference from the limiting news is proportional
to $\int^{2\epsilon}_{0}g(k)^{2}[1-h(k/\epsilon)]^{2}\,dk=O(\epsilon)$.
Thus packets with zero memory converge in the norm of Sec.~\ref{sec:packets}
to news whose time integral is $A_{0}$. Convergence in the flux norm
alone does not control the endpoint shears. Regularity allows an incoming
wave. Imposing stationarity at the endpoints or excluding incoming
radiation would further restrict homogeneous vacuum memory \citep{sky}.
The matter-driven memory of Ref.~\citep{memory} has independent
matter flux in the Bondi constraint.

The superboost charge of the electric packet depends on the integral
of the shear over its preceding history. With the lower limit fixed
at early times as in Eq.~\eqref{eq:regcharges}, that integral at
$u=0$ is 
\begin{equation}
IF_{S,\epsilon}(0)=-\frac{A_{0}}{\pi}\int^{\infty}_{0}\frac{g(k)h(k/\epsilon)}{k^{2}}\,dk=-\frac{A_{0}}{\pi\epsilon}\int^{\infty}_{0}\frac{h(x)}{x^{2}}\,dx+O(1).\label{eq:softangular}
\end{equation}
 Here $g(k)-1=O(k^{2})$ at small $k$, so the remainder is bounded.
Equation~\eqref{eq:regcharges} gives the electric angular charge
at $u=0$ as $\lambda^{3/2}(\lambda-2)IF_{S,\epsilon}(0)/(64\pi G)$.
For this family the magnitude of the charge grows as $1/\epsilon$
in the chosen frame, even though the memory and radiated energy remain
finite. The change in charge between two fixed retarded times converges,
since for any shear coefficient $F$ the primitive obeys $\partial_{u}(IF-uF)=-u\partial_{u}F$.

\subsection{A single sequence of regular AdS quadrupoles}

We now let the AdS radius and the low-frequency cutoff vary together
and extract the change in shear directly from the quadrupole metric
at finite radius. Take a real unit-normalized quadrupole $Y=Y_{2m}$
with gradient harmonic $U_{A}=D_{A}Y/\sqrt{6}$, and denote the regulated
spectral envelope by $a_{\epsilon}(k)=g(k)h(k/\epsilon)$. For each
$L$ we prescribe the normalizable cylinder stress by taking $B_{S}(k)=A_{0}a_{\epsilon}(k)/(\pi c_{S}k)$
in Eq.~\eqref{eq:regsource}, with $c_{S}=1/4$. The radial solution
of Sec.~\ref{sec:tubes} now satisfies the scalar Neumann boundary
condition, which selects the frequencies $k_{n}=(2n+3)/L$. With $\eta=L^{-2}$
the unnormalized radial mode has value $(-1)^{n}(k^{2}_{n}-\eta)$
at the cylinder. With $p=1/R$, $x=L\arctan(R/L)$ and $u=T-x$, the
electric master field $\psi=\psi_{S}$ is the sum of the outgoing
and incoming terms built from $P_{k}$ and $E_{k}$ in Eq.~\eqref{eq:tubemaster},
\begin{equation}
\psi=2\,\mathrm{Re}\sum_{n}\frac{A_{0}\Delta k\,a_{\epsilon}(k)}{\pi k(k^{2}-\eta)}e^{-iku}\,[P_{k}(p)+E_{k}(p)\overline{P_{k}(p)}],\qquad k=k_{n}.\label{eq:softmaster}
\end{equation}
 On the scalar grid $E_{k}(0)=-1$ and $P_{k}(0)=i(k^{2}-\eta)/2$.
Denote the leading outgoing coefficient by $F_{L}(u)$ and the full
boundary value $\psi(p=0,u)$ by $A_{b}(u)$. They obey 
\begin{equation}
F_{L}(u)=\frac{A_{0}}{\pi}\sum_{n}\Delta k\,a_{\epsilon}(k_{n})\frac{\sin(k_{n}u)}{k_{n}},\qquad A_{b}(u)=2F_{L}(u).\label{eq:softFL}
\end{equation}
 At each $L$ the normalizable data contain finitely many frequencies,
all above $\epsilon$.

We extract the subleading angular coefficient directly from the metric.
At fixed $u$, write $P=R\psi$ and let $K=3\psi/R+f_{L}\partial_{R}\psi-\partial_{u}\psi$
denote the coefficient of $R^{2}q_{AB}Y$ in the Regge--Wheeler metric
perturbation, with $f_{L}=1+R^{2}/L^{2}$. In outgoing coordinates
the radial wave equation gives the scalar Regge--Wheeler component
$h_{RR}=(\partial^{2}_{R}P)Y$. To pass to Bondi area radius, write
the gauge vector as $\xi^{u}=\alpha Y$, $\xi^{A}=BD^{A}Y$ and $\xi^{R}=SY$.
Define the finite-radius electric amplitudes $C_{R},H_{R}$ by $h^{B}_{AB}=RC_{R}H_{AB}$
and $h^{B}_{uA}=H_{R}D_{A}Y$ in Bondi gauge. Fixing the time and
angular coordinates at the cylinder gives 
\begin{align}
\alpha & =(\partial_{R}P-A_{b})/2,\qquad B=\tfrac{1}{2}\left[pA_{b}+p\psi-2\int^{p}_{0}\psi(p',u)\,dp'\right],\nonumber \\
S & =R(6B-K)/2,\qquad C_{R}=2RB,\qquad H_{R}=-f_{L}\alpha-S+R^{2}\partial_{u}B.\label{eq:softgauge}
\end{align}
 Solving $h^{B}_{RR}=h^{B}_{RA}=q^{AB}h^{B}_{AB}=0$ gives Eq.~\eqref{eq:softgauge}
and also sets $h^{B}_{uR}=0$. Since $D^{B}H_{AB}=-2D_{A}Y$, the
combination $n_{R}=3R(H_{R}+C_{R})/2$ isolates the angular aspect
on the tube. On the cut $u=0$, the finite-radius estimate of the
superboost charge for the gradient harmonic $U^{A}$ is $Q_{U,R}=\sqrt{6}n_{R}/(8\pi G)$.

At $u=0$ we evaluate the integral in Eq.~\eqref{eq:softgauge} for
the sine profile, retaining its lower endpoint. Let $S_{L}$ denote
the spectral sum below and $C_{{\rm in}},n_{{\rm in}}$ the contributions
with incoming phase $E_{k}(p)$. The result is 
\begin{align}
S_{L} & =\sum_{n}\Delta k\,\frac{a_{\epsilon}(k_{n})}{k^{2}_{n}-L^{-2}},\nonumber \\
C_{R}(0) & =\frac{A_{0}R}{\pi L^{2}}S_{L}+C_{{\rm in}},\qquad n_{R}(0)=-\frac{3A_{0}}{\pi}\left(1-\frac{R^{2}}{2L^{2}}\right)S_{L}+n_{{\rm in}}.\label{eq:softmetriccharge}
\end{align}
 The sum $S_{L}$ reproduces the $1/\epsilon$ term in Eq.~\eqref{eq:softangular}.
Resolving the finite term therefore requires the absolute errors in
both $S_{L}$ and $n_{R}(0)$ to tend to zero. In fixed length units
we choose the cutoff, the observation radius and the observation time
to scale as 
\begin{equation}
\epsilon=\tfrac{1}{4}L^{-1/4},\qquad R=L^{2/3},\qquad U=2L^{1/8}.\label{eq:diagonal}
\end{equation}
 The AdS frequency spacing then resolves the gap, $L\epsilon\to\infty$,
and the observation radius lies in the wave zone even for the lowest
retained frequencies, $R\epsilon\to\infty$. The observation time
grows without bound but remains short compared with the inverse cutoff,
$\epsilon U\to0$.

In $S_{L}$, replacing $(k^{2}-L^{-2})^{-1}$ by $k^{-2}$ costs $O(L^{-2}\epsilon^{-3})$.
For each positive integer $j$, let $O_{j}$ denote a bound whose
constant may depend on $j$. Poisson summation and differentiation
of the smooth cutoff then give a sum-to-integral error $O_{j}(\epsilon^{-1}(L\epsilon)^{-j})$.
The factor $R^{2}/(2L^{2})$ in Eq.~\eqref{eq:softmetriccharge}
contributes $O(R^{2}/(L^{2}\epsilon))$. All three errors vanish along
Eq.~\eqref{eq:diagonal}. The incoming wave on the tube is evaluated
at $u+2x$ and at its images separated by $\pi L$. Differentiating
the smooth spectral amplitude bounds its contribution to the angular
aspect by $O_{j}(R(\epsilon R)^{-j})$ throughout $|u|\leq U$. This
vanishes for sufficiently large $j$.

For the shear, the outgoing finite-radius corrections at $u=\pm U$
are $O(R/(L^{2}\epsilon)+(R\epsilon)^{-2})$, while omitting the low
frequencies changes the continuum shear by $O(\epsilon U)$. Hence
$C_{R}(U)-C_{R}(-U)\to A_{0}$. Independently, we insert Eq.~\eqref{eq:softgauge}
into $h^{B}_{uu}$ and project onto $Y_{2m}$ with the same sphere
integral used for $m_{2m}$. The resulting coefficient $h^{B}_{uu,2m}$
obeys, up to the decaying incoming wave, 
\begin{equation}
\frac{Rh^{B}_{uu,2m}}{2}=3F_{L}(u)+O\!\left(\frac{R^{2}}{L^{4}\epsilon^{2}}+\frac{R}{L^{2}\epsilon}+\frac{1}{R\epsilon}+\frac{1}{(R\epsilon)^{2}}\right).\label{eq:softmass}
\end{equation}
 Each error vanishes along the sequence \eqref{eq:diagonal}. The
metric therefore gives $\Delta m_{2m}=3A_{0}$, as predicted by the
vacuum mass constraint in the round frame. Let $F(u)=\lim_{\epsilon\to0}F_{S,\epsilon}(u)$
be the limiting outgoing shear coefficient. Fixing the integration
constants at the early end of each regulated packet gives $m_{2m}=3F$
in the limit, with $F(\pm\infty)=\pm A_{0}/2$.

At finite $L$ the packet returns after reflection. Regularity at
the center fixes the incoming term in Eq.~\eqref{eq:softmaster},
and Parseval's identity applied to Eq.~\eqref{eq:softFL} bounds
the squared norm of the news over one AdS cycle. On the first outgoing
passage the shear difference tends to $A_{0}$ along Eq.~\eqref{eq:diagonal},
with bounded integrated news flux as the cutoff is removed.

\subsection{What matching at spatial infinity determines}

To test whether matching at spatial infinity fixes the superboost
charge on a single cut, we vary the boundary stress near zero frequency
while keeping the Bondi frame, the charge prescription and the early
integration constants fixed. With $C_{h}=\int^{\infty}_{0}h(x)\,dx/x^{2}$,
Eq.~\eqref{eq:softmetriccharge} along the sequence \eqref{eq:diagonal}
gives 
\begin{equation}
\frac{n_{R}(0)}{3}=-\frac{A_{0}C_{h}}{\pi\epsilon}+\frac{A_{0}}{\pi}\int^{\infty}_{0}\frac{1-g(k)}{k^{2}}\,dk+o(1).\label{eq:finitepart}
\end{equation}
 The prescribed boundary stress fixes both the divergent term and
the finite term for this family. We vary the stress in the band $2\epsilon<k<3\epsilon$
using a smooth real profile $\gamma(x)$ with compact support in $2<x<3$
and $\int\gamma(x)\,dx/x^{2}=1$ and a real coefficient $b_{\epsilon}$.
We replace the envelope by 
\begin{equation}
a_{\epsilon}(k)\ \longmapsto\ a_{\epsilon}(k)+b_{\epsilon}\gamma(k/\epsilon).\label{eq:deformation}
\end{equation}
 For bounded $b_{\epsilon}$ the shift in shear at fixed $u$ is $O(|b_{\epsilon}|\epsilon|u|)$
and the change in news has squared norm $O(b^{2}_{\epsilon}\epsilon)$.
The change in the shear difference between $-U$ and $U$ is $O(|b_{\epsilon}|\epsilon U)$,
which vanishes. The estimates used in Eq.~\eqref{eq:diagonal} apply
to the added band and give a shift $-A_{0}b_{\epsilon}/(\pi\epsilon)+o(1)$
in $n_{R}(0)/3$.

Let $b$ be a real constant with units of inverse frequency. Taking
$b_{\epsilon}=\epsilon b$ preserves the pole and shifts the finite
part by $-A_{0}b/\pi$. Taking $b_{\epsilon}=-C_{h}+\epsilon b$ cancels
the pole in the stress-generated solution, giving the superboost charge
at $u=0$ 
\begin{equation}
Q_{U}(0)=\frac{3\sqrt{6}A_{0}}{8\pi^{2}G}\left[\int^{\infty}_{0}\frac{1-g(k)}{k^{2}}\,dk-b\right].\label{eq:tunedcharge}
\end{equation}
 Increasing $b$ by $\delta b$ shifts the limiting charge by $-3\sqrt{6}A_{0}\,\delta b/(8\pi^{2}G)$.
This shift comes from changing the prescribed finite-$L$ stress in
the band $2\epsilon<k<3\epsilon$. The change in the news vanishes
in the flux norm, while the $1/k^{2}$ weight in Eq.~\eqref{eq:softangular}
retains a finite contribution to the charge.

For a finite-$L$ metric check take $A_{0}=1$ and $g(k)=\exp[-k^{2}/(4-k^{2})]$
for $|k|<2$, extended by zero elsewhere. For the smooth cutoff in
the accompanying calculation $C_{h}/\pi=0.214814$. For this table,
$P$ denotes the scaled angular aspect $n_{R}(0)/3$ for the original
spectrum, and $\delta P$ its change upon setting $b_{\epsilon}=\epsilon$
in Eq.~\eqref{eq:deformation}. 
\[
\begin{array}{r|rrrr}
L & C_{R}(U)-C_{R}(-U) & \epsilon P & P+C_{h}/(\pi\epsilon) & \delta P\\
\hline 65\,536 & 0.875920 & -0.209442 & 0.343799 & -0.317595\\
262\,144 & 0.901886 & -0.211059 & 0.339801 & -0.318295\\
1\,048\,576 & 0.914312 & -0.212165 & 0.338999 & -0.318295\\
\hline \text{limit} & 1 & -0.214814 & 0.338612 & -0.318310
\end{array}
\]
 The memory converges slowly when the observation times $u=\pm U(L)$
scale as in Eq.~\eqref{eq:diagonal}. The shift in $P$ is already
close to $-1/\pi$ at the smallest AdS radius shown. With the spectrum
of Eq.~\eqref{eq:tunedcharge} we obtain the finite charge directly
from the metric, without a subtraction.

We apply the matching condition after taking the flat scattering limit
at fixed $\epsilon>0$, since finite-$L$ AdS has a timelike boundary.
For each regulated packet the waveform and its time primitives decay
rapidly on both null infinities. The angular aspect therefore vanishes
both at the early end of future null infinity and at the late end
of past null infinity.

Capone, Nguyen and Parisini assume finite endpoint angular aspects
in Eq.~(2.4b) of Ref.~\citep{matching}. Their Eq.~(5.36) relates
the antipodal values of the angular aspect at these two endpoints,
with a sign fixed by orientation. Every regulated packet satisfies
this relation for any $b$, so matching at fixed cutoff leaves the
finite shift in Eq.~\eqref{eq:tunedcharge} free. Equation~\eqref{eq:mem}
relates a different pair of endpoints, the early and late limits on
future null infinity. Extending the endpoint matching to the limiting
spacetime would require control of the falloff at spatial infinity
uniformly as $\epsilon\to0$.

A different order of limits selects a Bondi frame in which the late
field vanishes. Remove the cutoff in the regular flat-space master
field at fixed bulk radius. The integral converges absolutely at low
frequency since $kRj_{2}(kR)=O((kR)^{3})$. Let $v=u+2R$ be the advanced
time, $G_{1}$ a time primitive of $3F$ and $G_{2}$ a time primitive
of $G_{1}$. The quadrupole field is 
\begin{equation}
\psi=F(u)-F(v)+\frac{G_{1}(u)+G_{1}(v)}{R}+\frac{G_{2}(u)-G_{2}(v)}{R^{2}},\qquad G_{1}'=3F,\quad G_{2}'=G_{1}.\label{eq:fullsoft}
\end{equation}
 An additive constant in $G_{1}$ cancels between the two inverse
powers of $R$. At fixed $u$, the incoming term $F(v)$ tends to
$F_{+}=A_{0}/2$ as $R\to\infty$. Expanding the other incoming terms
at large $v$ gives the outgoing coefficient $F_{*}=F-F_{+}$ and
the subleading coefficient $G_{1*}=-3\int^{\infty}_{u}(F(s)-F_{+})\,ds$.
In the Bondi frame in which the late field vanishes, with no independent
Coulomb data, the aspects are $m_{2m}=3F_{*}$ and $N_{A}=G_{1*}D_{A}Y$.
The late mass aspect now vanishes, while the memory is still $A_{0}$.

Using $\int^{\infty}_{0}(F_{+}-F(s))\,ds=(A_{0}/\pi)\int^{\infty}_{0}(1-g(k))\,dk/k^{2}$,
we recover Eq.~\eqref{eq:tunedcharge} with $b=0$ at $u=0$. Retaining
the incoming field as the cutoff is removed thus selects the late-vacuum
reference for this family. Equation~\eqref{eq:memoryenergy} shows
that the energy cost of the deformations in Eq.~\eqref{eq:deformation}
vanishes in the limit. The limiting waveform fixes the memory and
the change in superboost charge between finite retarded times, while
the charge on any one cut also depends on the low-frequency boundary
stress left free by matching.

\section{Quadrupole energies at second order\label{sec:massenergy}}

We compute the second-order AdS energies of the regular magnetic and
electric quadrupoles and compare them with the energy in one outgoing
pulse. For the magnetic wave of Sec.~\ref{sec:tubes}, the linear
mass aspect vanishes even though the news is nonzero. We obtain its
energy from the bulk Hamiltonian constraint. For the electric wave
we use the boundary density two-point function, which also lets us
follow the energy as the low-frequency cutoff is removed. We hold
the boundary metric fixed, evolve in physical time $T=Lt$ and assign
zero energy to the AdS vacuum \citep{him}. With $\alpha$ the wave
amplitude, we write the metric as $g=g_{{\rm AdS}}+\alpha h^{[1]}+\alpha^{2}h^{[2]}+\cdots$.
A superscript $[j]$ denotes the coefficient of $\alpha^{j}$ in any
perturbative quantity. These quadratic mode energies also enter studies
of nonlinear gravitational dynamics in AdS \citep{dias}.

\subsection{The monopole constraint in AdS}

To find the AdS energy induced by the wave, we solve the monopole
part of the Hamiltonian constraint on the slice $T=0$. For the quadrupole,
write $d_{2}=\lambda-2=4$. In Regge--Wheeler gauge the vector master
field $\psi(T,R)$ of Eq.~\eqref{eq:tubemaster} gives the first-order
metric components 
\begin{equation}
h^{[1]}_{TA}=f_{L}\partial_{R}(R\psi)V_{A},\qquad h^{[1]}_{RA}=\frac{R}{f_{L}}\partial_{T}\psi\,V_{A},\qquad f_{L}=1+R^{2}/L^{2}.\label{eq:massRW}
\end{equation}
 Here $\partial_{R}$ holds $T$ fixed. For the real spectral profile
of Eq.~\eqref{eq:worked}, $\partial_{T}\psi$ vanishes at $T=0$.
Let $\gamma_{ij}$ be the induced metric, with $i,j$ spatial indices
on this slice. It is unperturbed at first order, and the wave enters
the initial data through the extrinsic curvature. Let $D_{i}$ be
the covariant derivative of $\gamma_{ij}$. With shift $\beta_{i}$
and lapse $N$, the extrinsic curvature is $K_{ij}=(D_{i}\beta_{j}+D_{j}\beta_{i}-\partial_{T}\gamma_{ij})/(2N)$
and its trace is $K=\gamma^{ij}K_{ij}$. Using the inverse background
spatial metric $\gamma^{ij}_{(0)}$ to raise indices at this order,
we find 
\begin{equation}
K^{[1]}_{RA}=\frac{d_{2}\psi}{2R\sqrt{f_{L}}}V_{A},\qquad K^{[1]}_{AB}=\frac{\sqrt{f_{L}}}{2}\partial_{R}(R\psi)S_{AB},\qquad\gamma^{ij}_{(0)}K^{[1]}_{ij}=0.\label{eq:massK}
\end{equation}
 In obtaining $K^{[1]}_{RA}$ we used the master equation $\partial^{2}_{T}\psi=f_{L}\partial_{R}(f_{L}\partial_{R}\psi)-\lambda f_{L}\psi/R^{2}$
to combine the time derivative of $h^{[1]}_{RA}$ with the radial
derivative of the shift.

The total mass follows from the spherical average of the Hamiltonian
constraint. In area radius $R$, define the second-order enclosed
mass $\mathcal{M}(R)$ by writing the monopole radial metric as $[f_{L}-2G\alpha^{2}\mathcal{M}(R)/R]^{-1}$
through this order. The coefficient of $\alpha^{2}$ in the intrinsic
scalar curvature $\mathcal{R}^{(3)}$ of the slice is then $4G\mathcal{M}'(R)/R^{2}$,
where the prime denotes a radial derivative. Since $\gamma^{[1]}_{ij}=0$
and $K^{[1]}_{ij}$ is traceless, the vacuum constraint $\mathcal{R}^{(3)}+K^{2}-K_{ij}K^{ij}=-6/L^{2}$
sets this quantity equal to the spherical average of $K^{[1]}_{ij}K^{[1]ij}$.
With the harmonic norms $\int V_{A}V^{A}\,d\Omega=1$ and $\int S_{AB}S^{AB}\,d\Omega=2d_{2}$,
we find 
\begin{equation}
\mathcal{M}'(R)=\frac{d_{2}}{32\pi GR^{2}}\left[f_{L}\{\partial_{R}(R\psi)\}^{2}+d_{2}\psi^{2}\right],\qquad\mathcal{M}(0)=0.\label{eq:massradial}
\end{equation}
 The radial mass density is nonnegative. Integrating outward from
the regular center fixes the enclosed mass at every radius. For an
exterior solution an arbitrary integration constant would add a Schwarzschild--AdS
monopole.

For the magnetic packet we write $E_{L}=E^{[2]}_{L,V}=\mathcal{M}(\infty)$
for the coefficient of $\alpha^{2}$ in the total energy. To express
this coefficient in terms of the normal modes, we integrate Eq.~\eqref{eq:massradial}
by parts. The surface term is proportional to $[f_{L}\psi^{2}/R]^{\infty}_{0}$.
The regular quadrupole behaves as $O(R^{3})$ at the origin, and normalizability
gives $\psi=O(R^{-1})$ at the AdS boundary, so both endpoints give
zero. In the coordinate $x=L\arctan(R/L)$ we obtain 
\begin{equation}
E_{L}=\frac{d_{2}}{32\pi G}\int^{\pi L/2}_{0}\left[(\partial_{x}\psi)^{2}+\lambda(R^{-2}+L^{-2})\psi^{2}\right]_{T=0}dx.\label{eq:massham}
\end{equation}
 On an arbitrary slice the integrand acquires a term $(\partial_{T}\psi)^{2}$.
The wave equation conserves the resulting energy for a regular center
and reflecting AdS boundary. With our expansion in $\alpha$, the
Hamiltonian second variation of the mass is $2E_{L}$.

Define the radial operators $\mathcal{D}_{j}=\partial_{x}-j/R$ for
$j=1,2$, and let $\mathcal{D}^{\dagger}_{j}$ denote the formal adjoint
with respect to $dx$. The modes normalized by the cylinder stress
in Eq.~\eqref{eq:tubemaster} are proportional to $\mathcal{D}_{2}\mathcal{D}_{1}\sin(k_{n}x)$
with $k_{n}=(2n+4)/L$. Using $\eta=L^{-2}$ and $\mathcal{D}^{\dagger}_{j}\mathcal{D}_{j}=-\partial^{2}_{x}+j(j-1)(R^{-2}+\eta)-j^{2}\eta$,
we find 
\begin{equation}
\int^{\pi L/2}_{0}[\mathcal{D}_{2}\mathcal{D}_{1}\sin(k_{n}x)]^{2}dx=\frac{\pi L}{4}(k^{2}_{n}-\eta)(k^{2}_{n}-4\eta).
\end{equation}
 The surface terms vanish since $\sin(k_{n}x)$ and the Dirichlet
quadrupole both vanish at the endpoints. Orthogonality eliminates
the cross terms between distinct modes. For the real packet specified
by $B_{V}(k)=-J_{0}kA(k)/2$ and its conjugate, Eq.~\eqref{eq:massham}
then gives the finite-$L$ energy 
\begin{equation}
E_{L}=\frac{9J^{2}_{0}}{256G}\sum_{n}\Delta k\,k^{4}_{n}A(k_{n})^{2}\,\frac{k^{2}_{n}-L^{-2}}{k^{2}_{n}-4L^{-2}},\qquad\Delta k=2/L.\label{eq:massfinite}
\end{equation}
 On the unit cylinder of Sec.~\ref{sec:cylinder} this conserved
energy is the charge for translations in physical time $T$. Let $\tau^{[2]}_{tt}$
denote the coefficient of $\alpha^{2}$ in the Fefferman--Graham
datum $g_{(3)tt}$. The cylinder energy then gives 
\begin{equation}
E_{L}=\frac{3L}{16\pi G}\int_{S^{2}}\tau^{[2]}_{tt}\,d\Omega,\qquad\frac{1}{4\pi}\int_{S^{2}}\tau^{[2]}_{tt}\,d\Omega=\frac{4GE_{L}}{3L}.\label{eq:massstress}
\end{equation}
 Regularity at the center thus fixes a positive second-order energy
monopole for a nonzero wave whose first-order boundary stress is purely
axial.

\subsection{Bondi flux and the mass during the pulse}

We use the outgoing news to compute the Bondi mass $M_{B}(u)$ on
the sphere $S_{u}$ and compare its total decrease with the AdS energy.
At future null infinity the first-order shear is $C^{[1]}_{AB}=-3J_{0}w'(u)S_{AB}/8$,
where $w(u)=\int^{\infty}_{0}A(k)\cos(ku)\,dk$. Substituting in the
vacuum Bondi mass equation and integrating over the round sphere \citep{cfr}
gives the instantaneous mass loss and the energy $E_{{\rm rad}}$
radiated over the full pulse at second order, 
\begin{align}
-\partial_{u}M^{[2]}_{B} & =\frac{1}{32\pi G}\int_{S^{2}}(\partial_{u}C^{[1]}_{AB})(\partial_{u}C^{[1]AB})\,d\Omega=\frac{9J^{2}_{0}}{256\pi G}[w''(u)]^{2},\nonumber \\
E_{{\rm rad}} & =\frac{9J^{2}_{0}}{256G}\int^{\infty}_{0}k^{4}A(k)^{2}\,dk=\lim_{L\to\infty}E_{L}.\label{eq:massmatch}
\end{align}
 Here we used $\int^{\infty}_{-\infty}(w'')^{2}du=\pi\int^{\infty}_{0}k^{4}A^{2}dk$
for the cosine transform. In terms of the transverse boundary momentum
$v=J_{0}w''$ in Eq.~\eqref{eq:regmap}, the outgoing power is $9v^{2}/(256\pi G)$.
Since $A(k)$ is smooth and supported away from $k=0$, the sum in
Eq.~\eqref{eq:massfinite} tends to the integral in Eq.~\eqref{eq:massmatch},
with leading curvature correction $27J^{2}_{0}\int k^{2}A^{2}dk/(256GL^{2})$.
The correction vanishes as $L$ increases, leaving the energy of one
outgoing pulse.

To obtain the mass $M_{B}(u)$ from its loss rate we match the early
Bondi mass of this regular isolated solution to its Arnowitt--Deser--Misner
(ADM) mass at spatial infinity \citep{matching}. We can evaluate
the ADM mass directly on the initial spatial slice by setting $f_{L}=1$
in Eq.~\eqref{eq:massradial}. For the packet in Eq.~\eqref{eq:packet},
the spherical Bessel norm $\int^{\infty}_{0}\mathcal{J}_{2}(kR)\mathcal{J}_{2}(k'R)\,dR=(\pi/2)\delta(k-k')$
gives precisely $E_{{\rm rad}}$. Integrating the mass loss in Eq.~\eqref{eq:massmatch}
from this initial value gives 
\begin{equation}
M^{[2]}_{B}(u)=\frac{9J^{2}_{0}}{256\pi G}\int^{\infty}_{u}[w''(u')]^{2}\,du',\qquad M^{[2]}_{B}(0)=\tfrac{1}{2}E_{{\rm rad}}.\label{eq:masscut}
\end{equation}
 The news flux of this packet is even in $u$. Half the initial energy
has therefore escaped by $u=0$, and the late Bondi mass vanishes
to this order. An independently specified interior mass would add
a constant to $M_{B}(u)$ while leaving the flux unchanged.

As a numerical example, take the normalized bump on $1<k<2$ of Sec.~\ref{sec:tubes}
and set $G=J_{0}=1$ in the same frequency units. Integrating the
radial constraint \eqref{eq:massradial} for the full Jacobi packet
gives energies $0.258892473$, $0.258833266$ and $0.258818410$ for
$L=64,128,256$, respectively. At each AdS radius the spectral sum
agrees with the radial integral to within $2\times10^{-13}$ in absolute
energy. The limiting value is $0.258813457840$. Computing the news
directly in retarded time and integrating its square over $|u|<256$
gives $0.258813457837$. In the flat limit the positive energy fixed
by the second-order AdS constraint equals the energy carried to null
infinity in one outgoing pulse.

\subsection{Energy of the electric quadrupole\label{sec:electricenergy}}

We use the boundary density of the electric quadrupole to find how
much energy its low-frequency modes carry as displacement memory develops.
Let $\mathcal{T}_{2m}=\int d\Omega\,Y_{2m}T_{tt}$ for a real unit-normalized
harmonic, with $T_{ij}$ the physical stress tensor of Sec.~\ref{sec:cylinder}.
The vacuum two-point function of $\mathcal{T}_{2m}$ fixes the normalization
of each regular electric mode. For two insertions with Euclidean time
separation $t_{E}>0$ on the unit cylinder, set $q=e^{-t_{E}}$ and
let $z$ be the cosine of their angular separation. The angular projection
uses the Legendre polynomial $P_{2}(z)=(3z^{2}-1)/2$. We abbreviate
the denominator by $D=1-2qz+q^{2}$. Let $C_{T}$ normalize the flat-space
stress-tensor two-point function and $R_{n}$ denote the spectral
weight at cylinder frequency $\omega_{n}=2n+3$. Mapping the correlator
to the cylinder and projecting onto the quadrupole gives 
\begin{align}
\langle\mathcal{T}_{2m}(t_{E})\mathcal{T}_{2m}(0)\rangle & =2\pi C_{T}q^{3}\int^{1}_{-1}dz\,P_{2}(z)\left[\frac{(2q-(1+q^{2})z)^{2}}{D^{5}}-\frac{1}{3D^{3}}\right]=\sum_{n\geq0}R_{n}q^{\omega_{n}},\nonumber \\
R_{n} & =\pi C_{T}\,\frac{\omega^{2}_{n}-1}{\omega_{n}(\omega^{2}_{n}-4)},\qquad\omega_{n}=2n+3.\label{eq:electricresidue}
\end{align}
 Expanding the integral in $q$ gives the weights $R_{n}$, with $C_{T}=3L^{2}/(\pi^{3}G)$
in Einstein gravity \citep{ctnorm}. Each weight is the squared matrix
element of the density between the vacuum and the normalized electric
graviton of frequency $\omega_{n}$.

Let $t_{n}$ be the coefficient of $e^{-i\omega_{n}t}$ in the first-order
expectation value of $\mathcal{T}_{2m}$. By Eq.~\eqref{eq:regsource},
$t_{n}=3L(-1)^{n}\Delta k\,B_{S}(k_{n})/(16\pi G)$. The squared amplitude
of the corresponding graviton is $|t_{n}|^{2}/R_{n}$, and its energy
for translations in physical time is $k_{n}=\omega_{n}/L$. Summing
over the packet gives its second-order electric energy $E^{[2]}_{L,S}$,
\begin{equation}
E^{[2]}_{L,S}=\sum_{n}k_{n}\frac{|t_{n}|^{2}}{R_{n}}=\frac{3}{128G}\sum_{n}\Delta k\,k^{2}_{n}|B_{S}(k_{n})|^{2}\frac{k^{2}_{n}-4/L^{2}}{k^{2}_{n}-1/L^{2}},\qquad\Delta k=\frac{2}{L}.\label{eq:electricenergy}
\end{equation}
 Every occupied mode contributes positively, including the lowest
mode at $3/L$. There is an independent check at null infinity. The
tensor harmonic has $\int H_{AB}H^{AB}d\Omega=12$ for $\ell=2$,
so the integrated Bondi flux is $3\int du\,(\partial_{u}F_{S})^{2}/(8\pi G)$.
Inserting Eq.~\eqref{eq:F} with $c_{S}=1/4$ gives $3\int^{\infty}_{0}dk\,k^{2}|B_{S}(k)|^{2}/(128G)$,
the flat limit of Eq.~\eqref{eq:electricenergy} for a packet with
a fixed frequency band. For the density profile $d(u)=\mu_{0}w(u)$
of Sec.~\ref{sec:packets} with the spectral envelope used there
and $G=\mu_{0}=1$, the mode sum gives $0.01802246$ at $L=64$ and
$0.01802788$ at $L=256$. Direct integration of the outgoing news
gives $0.01802824$.

For the memory packet in Sec.~\ref{sec:memory}, $B_{S}(k)=4A_{0}a_{\epsilon}(k)/(\pi k)$.
The factor $k^{2}$ in the energy cancels the $1/k^{2}$ in the squared
amplitude. Along Eq.~\eqref{eq:diagonal}, $L\epsilon\to\infty$,
so the finite-radius correction tends to unity uniformly on the occupied
modes. The sum gives 
\begin{equation}
\lim_{L\to\infty}E^{[2]}_{L,S}=\frac{3A^{2}_{0}}{8\pi^{2}G}\int^{\infty}_{0}g(k)^{2}\,dk.\label{eq:memoryenergy}
\end{equation}
 This energy is finite and positive for nonzero $A_{0}$. The bounded
deformations in Eq.~\eqref{eq:deformation} change $a_{\epsilon}$
only in a band of width $\epsilon$. Their contribution to the energy
vanishes with $\epsilon$. For both quadrupoles the AdS energy thus
tends to the energy in one outgoing pulse. In the electric case, families
with the same displacement memory can carry this same energy and have
different superboost charges.

\section{Averaged null energy of the regular waves}

We use the averaged null energy condition to test the boundary stresses
that give the charges above. At finite AdS radius the normal modes
of both parities give a vanishing first-order integral on every complete
null line. At second order we compare its average over orientations
with the independently calculated quadrupole energy and use the CFT
energy detector to determine the sign on an individual line.

\subsection{Pointwise energy and the linear null integral}

We first compare the local null energy of a linear perturbation with
its integral along a complete boundary null line. At a point on the
cylinder, choose a unit spatial direction $n^{A}$ and form the null
vector $k^{i}=(1,n^{A})$. Write $\langle\cdot\rangle_{n}$ for the
uniform average over the unit circle of directions $q_{AB}n^{A}n^{B}=1$.
For any real traceless stress this gives 
\begin{equation}
\langle\tau_{ij}k^{i}k^{j}\rangle_{n}=\tau_{tt}+\tfrac{1}{2}q^{AB}\tau_{AB}=\tfrac{3}{2}\tau_{tt}.\label{eq:nec}
\end{equation}
 Suppose the energy monopole vanishes at a given time on the boundary
cylinder. If every null contraction were nonnegative, Eq.~\eqref{eq:nec}
would imply $\tau_{tt}\geq0$ everywhere on the sphere. Its integral
vanishes, so $\tau_{tt}=0$ pointwise. The contraction then vanishes
in every direction, which sets the remaining stress components to
zero. For a pure $\ell\geq2$ harmonic the energy monopole vanishes.
On every time slice on which the stress is nonzero there is therefore
a point and a null direction with negative contraction. The argument
applies equally to a regular wave, so a negative contraction gives
no evidence of a singularity at the center.

A purely spatial traceless stress likewise has eigenvalues of opposite
sign wherever it is nonzero. If it remains purely spatial for all
cylinder times, conservation makes it transverse on each sphere. The
only smooth transverse traceless two-tensor on the round $S^{2}$
is zero.

The regular AdS modes saturate the averaged null energy condition
on every complete null line of the flat boundary at first order. To
see this directly, map the line to the boundary cylinder. Its spatial
projection is a great semicircle. Rotate the semicircle to the equator
and let $s$ denote signed angular distance from its midpoint. Choose
the longitude $\phi$ to increase along the ray. Both the cylinder
time $t$ and $\phi$ then increase by $s$ from their midpoint values
as $s$ runs from $-\pi/2$ to $\pi/2$. The cylinder tangent $K=\partial_{t}+\partial_{\phi}$
has $K^{t}=1$. Let $\alpha$ be the real wave amplitude and $T^{[p]}_{ij}$
the coefficient of $\alpha^{p}$ in the physical cylinder stress.
For the corresponding boundary null line $\gamma$, define the weighted
cylinder integral $\mathcal{I}^{[p]}_{\gamma}$ by 
\begin{equation}
\mathcal{I}^{[p]}_{\gamma}=\int^{\pi/2}_{-\pi/2}\cos^{3}s\,T^{[p]}_{ij}K^{i}K^{j}\,ds.\label{eq:modeanec}
\end{equation}
 We denote the averaged null energy operator on the affinely parametrized
flat boundary line by $\mathcal{E}_{\gamma}$. The corresponding coefficient
of $\langle\mathcal{E}_{\gamma}\rangle$ is a positive multiple of
$\mathcal{I}^{[p]}_{\gamma}$, with the factor fixed once the conformal
frame and affine normalization are chosen \citep{cylanec}. At first
order $T^{[1]}_{ij}=3L^{2}\tau_{ij}/(16\pi G)$.

For the calculation on the equator we use complex spherical harmonics
with $Y_{\ell m}\propto e^{im\phi}$. Their real and imaginary parts
give the real harmonic basis of Sec.~\ref{sec:cylinder} after normalization.
For a positive-frequency mode $e^{-i\omega t}Y_{\ell m}$, the phase
along the ray is $e^{-i(\omega-m)s}$ up to a constant. On the equator
$Y_{\ell m}$ vanishes unless $\ell-m$ is even, and $V_{\phi}$ vanishes
unless $\ell-m$ is odd. For the surviving harmonics in either sector,
the frequency along the ray, $q=\omega-m$, is a positive odd integer.
Since $4\cos^{3}s=3\cos s+\cos3s$, only $q=1$ and $q=3$ can contribute
to Eq.~\eqref{eq:modeanec}.

Stress conservation removes precisely these terms. In the contraction
of Eq.~\eqref{eq:ward} with $K^{i}K^{j}$, let $A_{S}$ denote the
coefficient of $aY_{\ell m}$ in the scalar sector and $A_{V}$ the
coefficient of $bV_{\phi}$ in the vector sector. The two coefficients
are 
\begin{align}
A_{S} & =\frac{3}{2}-\frac{2\omega m}{\lambda}+\left(1-\frac{2\omega^{2}}{\lambda}\right)\frac{\lambda/2-m^{2}}{\lambda-2},\nonumber \\
A_{V} & =2\left(1-\frac{\omega m}{\lambda-2}\right),\qquad\lambda=\ell(\ell+1).\label{eq:anecweights}
\end{align}
 For $\omega=\ell+1+2n$ the only scalar pairs $(n,m)$ that give
$q=1$ or $3$ are $(0,\ell)$, $(0,\ell-2)$ and $(1,\ell)$, and
$A_{S}$ vanishes in all three cases. For $\omega=\ell+2+2n$ the
only vector pair is $(0,\ell-1)$, for which $\omega m=\lambda-2$.
The complex conjugate modes give the same cancellation. By linearity
the averaged null energy of every finite packet in Eq.~\eqref{eq:regsource}
vanishes at first order on each line, already at finite AdS radius.

The flat boundary also gives a spectral criterion for more general
stress tensors. Let $\tau_{ij}$ be a real, conserved, traceless stress
of Schwartz class on the flat boundary $\mathbb{R}^{1,2}$, and let
$\widetilde{\tau}_{ij}(p)$ be its Fourier transform at momentum $p$.
For a boundary point $X$ and a constant null tangent $k$, parametrize
the line through $X$ by $X+\sigma k$, with affine parameter $\sigma$.
The integrals $\int_{\mathbb{R}}d\sigma\,k^{i}k^{j}\tau_{ij}(X+\sigma k)$
vanish for all such lines if and only if the stress has no spacelike
Fourier components. Fourier transformation in $X$ restricts the momentum
to $p\cdot k=0$, which excludes timelike $p$. For the converse,
choose flat boundary coordinates $(t,x,y)$ in which a given spacelike
momentum is $p=(0,p_{x},0)$. Conservation sets the components with
an $x$ index to zero, and the trace condition gives $\widetilde{\tau}_{yy}=\widetilde{\tau}_{tt}$.
The two null vectors $(1,0,\pm1)$ then give $2(\widetilde{\tau}_{tt}\pm\widetilde{\tau}_{ty})=0$.
This accounts for all the remaining components. Continuity of the
Fourier transform supplies the result on the null cone.

The Minkowski vacuum saturates the averaged null energy condition
\citep{anec}. Consider a differentiable family of physical states
passing through the vacuum with either sign of the perturbation. Each
complete null integral has a minimum there, so its first variation
vanishes, provided we may differentiate under the integral. For a
Schwartz stress variation the Fourier argument then excludes spacelike
support. This recovers one of the conditions in the reconstruction
of Ref.~\citep{recon}, which uses the intersection of a bulk light
cone with the AdS boundary (a light-cone cut). That reconstruction
also assumes the gauge and falloff conditions stated there. The regular
packets therefore satisfy, line by line, the linear constraint on
physical perturbations about the CFT vacuum.

\subsection{The null integral at second order\label{sec:quadraticanec}}

We now determine the sign of the quadratic null average for an individual
line and check its normalization by averaging over orientations. Here
$E^{[2]}_{L}$ denotes the second-order energy for translations in
physical time $T$ of whichever quadrupole is under consideration,
$E^{[2]}_{L,S}$ for the electric packet or $E^{[2]}_{L,V}$ for the
magnetic packet, as computed in Sec.~\ref{sec:massenergy}. Fix the
semicircle representing the line $\gamma$ on the unit cylinder and
the time of its midpoint. A bar denotes the uniform average over spatial
rotations of the packet with $\gamma$ held fixed. We apply this average
to the second-order coefficient $\mathcal{I}^{[2]}_{\gamma}$ defined
in Eq.~\eqref{eq:modeanec}. The averaged momentum density vanishes,
and tracelessness fixes the isotropic pressure to half the averaged
energy density. Since the cylinder time is $t=T/L$, the energy for
translations in $t$ is $LE^{[2]}_{L}$. Conservation then gives $\overline{T^{[2]}_{tt}}=LE^{[2]}_{L}/(4\pi)$
at every time. With $\int^{\pi/2}_{-\pi/2}\cos^{3}s\,ds=4/3$, we
obtain 
\begin{equation}
\overline{\mathcal{I}^{[2]}_{\gamma}}=\int^{\pi/2}_{-\pi/2}ds\,\cos^{3}s\,\overline{T^{[2]}_{ij}K^{i}K^{j}}=\frac{LE^{[2]}_{L}}{2\pi}.\label{eq:anecaverage}
\end{equation}
 Equations~\eqref{eq:massfinite} and \eqref{eq:electricenergy}
therefore give a strictly positive mean for each nonzero packet in
this normalization.

For an individual line the sign can be obtained from the boundary
theory. Let $|0\rangle$ denote the vacuum and $|g\rangle$ the first-order
graviton packet. The state is $|0\rangle+\alpha|g\rangle+O(\alpha^{2})$.
The averaged null energy operator $\mathcal{E}_{\gamma}$ is positive
and annihilates the vacuum \citep{anec}. Its quadratic expectation
value is therefore $\langle g|\mathcal{E}_{\gamma}|g\rangle$. To
evaluate its sign for this state, make a conformal transformation
that takes the line to an energy detector at null infinity in the
boundary theory \citep{collider}. For a stress-tensor state of future-directed
timelike momentum $p$, let $M=\sqrt{-p^{2}}$ be its invariant mass.
In two-derivative Einstein gravity the rest-frame detector matrix
is $M/(2\pi)$ times the identity on the two polarizations \citep{colliderstress}.
In the detector frame write $p=(p^{0},\mathbf{p})$ and let the unit
spatial vector $\mathbf{n}$ point toward the detector. The boosted
energy per unit angle in that direction is 
\begin{equation}
\frac{M^{3}}{2\pi(p^{0}-\mathbf{p}\cdot\mathbf{n})^{2}}.\label{eq:anecdetector}
\end{equation}
 The detector commutes with translations, so the flux is the integral
of Eq.~\eqref{eq:anecdetector} against the positive momentum measure
of the transformed packet. This proves strict positivity on each complete
line for a nonzero normalizable graviton packet of either parity at
this order. Its value for a specified orientation depends on the packet's
momentum distribution in that frame.

This argument applies to every regulated electric packet in Sec.~\ref{sec:memory},
including the deformations that shift its angular charge. Removing
the cutoff leaves the physical energy in Eq.~\eqref{eq:memoryenergy}
finite. The squared one-graviton norm weights each mode energy by
$1/k_{n}$, as seen in Eq.~\eqref{eq:electricenergy}. Choose a fixed
low frequency $k_{*}>0$ above the cutoff $\epsilon$. For nonzero
memory the contribution to the norm squared from this band grows as
$\int^{k_{*}}_{\epsilon}dk/k$ as $\epsilon\to0$. A limiting null
integral on a specified ray therefore requires a separate convergence
argument and a choice of affine normalization as $L$ increases. At
finite $L$ every nonzero regulated packet has positive averaged null
energy at second order, so this condition admits memory families with
different limiting superboost charges.

\section{Discussion}

For the smooth extended BMS algebra $\mathrm{Vect}(S^{2})\ltimes\mathfrak{s}$,
we propose expressions for the generators in terms of the stress tensor
on the fixed AdS boundary cylinder. For regular linearized waves,
Eqs.~\eqref{eq:regmap} and~\eqref{eq:regcharges} give the corresponding
charges on each cut of the first outgoing pulse. The density fixes
the electric shear and the transverse momentum fixes the magnetic
news for every radiative harmonic. For packets with vanishing early
Coulomb field, the Bondi constraints then fix the supertranslation
and angular charges. A magnetic quadrupole gives a direct check. At
the center of the pulse its shear vanishes, but its smooth superrotation
charge retains the preceding evolution of the shear. The finite-radius
metric gives the same charge.

The distinction between a waveform and the charge on a single cut
becomes important when low frequencies are included. The regular packets
approximate any linearized outgoing news of finite radiated energy
in the Bondi flux norm. The superboost flux also depends on a time
moment of the electric news, as is known from the flat-space balance
laws \citep{multipoleflux}. For the electric quadrupoles, Eq.~\eqref{eq:tunedcharge}
exhibits the consequence for the reconstructed metric. Changing the
AdS stress in a shrinking frequency interval leaves the limiting waveform
and its memory unchanged and shifts the charge by a calculable finite
amount. Each family uses the same generator, Bondi frame and charge
prescription. The difference in charge between two finite retarded
times is fixed by the waveform.

The energy and the null integrals provide independent checks on the
packets used in this construction. For both quadrupoles the second-order
AdS energy tends to the energy radiated in one outgoing pulse. The
low-frequency changes that shift the superboost charge cost vanishing
energy in this limit, as Eq.~\eqref{eq:memoryenergy} shows. At finite
AdS radius the boundary null integral of a regular packet vanishes
at first order on every complete line. At second order the energy
detector of the dual theory gives a positive integral for every nonzero
packet in Einstein gravity. The stresses used to obtain the charges
therefore pass this necessary CFT state test.

The singular examples in the appendices fail the same test. A pure
higher exterior multipole has a negative linear null average on some
lines and diverges at the AdS center (Appendix~\ref{app:exterior}).
The exact Lowe--Ramirez boundary stress gives negative averages even
on lines that avoid the angular defects. A transverse crossing of
a regular part of the bulk wavefront gives only a finite tidal impulse
(Appendix~\ref{app:shock}). The multipole stress is excluded as
a leading perturbation about the CFT vacuum, and a sequence of ordinary
states can approach the shock stress only if convergence fails for
some complete-line averages.

An open question is whether stronger falloff at spatial infinity selects
a unique limiting superboost charge for a given memory waveform. At
fixed infrared cutoff, every packet obeys the same antipodal matching
condition in the flat scattering problem. Requiring that falloff to
hold uniformly as the cutoff is removed would give a concrete test
of which deformations in Eq.~\eqref{eq:deformation} survive. Under
the conditions studied here, the AdS stress history fixes the charge
for each regulated packet, while the limiting waveform fixes only
its change between cuts. It remains open whether the proposed generators,
without further modification, close under commutation on the space
of asymptotically flat radiative states.
\begin{acknowledgments}
Y.W. and J.Y. thank the Graduate School at Brown University for support.
\end{acknowledgments}

\appendix

\section{Exterior multipoles with a singular center\label{app:exterior}}

The pure exterior multipoles with $\ell\geq2$ violate the boundary
averaged null energy condition and have a singularity at the center
of AdS. To see how both properties follow from the same boundary data,
consider a single harmonic in Eq.~\eqref{eq:ward}. Let $\mu$ be
the mass multipole amplitude and $J$ the axial multipole amplitude.
We use the Legendre polynomial $P_{\ell}$ normalized by $P_{\ell}(1)=1$,
with a prime denoting differentiation with respect to its argument.
The boundary profiles depend on $\sin t$ and the bulk profiles on
$\chi=\sqrt{1+r^{2}}\sin t/r$. The corresponding stress coefficients
and gauge-invariant master fields are \citep{recon} 
\begin{align}
a & =\frac{\mu}{L}P_{\ell}(\sin t), & b & =\frac{2J}{L^{2}\lambda}P'_{\ell}(\sin t),\label{eq:exsource}\\
\Phi_{S} & =\frac{6\mu}{L\lambda(\lambda-2)}P_{\ell}(\chi), & \Phi_{V} & =-\frac{6J}{L^{2}r\lambda(\lambda-2)}P'_{\ell}(\chi),\qquad\chi=\frac{\sqrt{1+r^{2}}}{r}\sin t.\label{eq:exmaster}
\end{align}
 At fixed $t$ with $\sin t\ne0$, $\chi$ grows in magnitude as $1/r$
toward the center. The leading power of $P_{\ell}$ then gives a divergence
proportional to $r^{-\ell}$ in either master field. In the central
flat patch $\chi\to1+u/R$. Passing to Bondi area radius gives 
\begin{equation}
C_{AB}=0,\qquad m=\tfrac{3}{4}\mu Y,\qquad N_{A}=uD_{A}m+\tfrac{3}{2}JV_{A}.\label{eq:exaspects}
\end{equation}
 To add the independent electric moment, take the scalar solution
with amplitude $E$ in place of $\mu$ and apply $2\partial_{t}/(L\sqrt{\lambda})$.
This adds $3EU_{A}/2$ to $N_{A}$. At fixed $u$ define the rescaled
cylinder density $\rho=\lim_{L\to\infty}L\tau_{tt}(t_{L})$ and momentum
$j_{A}=\lim_{L\to\infty}L^{2}\tau_{tA}(t_{L})$. In terms of these
data, the exterior charge $Q_{{\rm ext}}$ from Eq.~\eqref{eq:charge}
is 
\begin{equation}
Q_{{\rm ext}}[f,Z]=\frac{3}{16\pi G}\int_{S^{2}}\left[f\rho+Z^{A}\left(j_{A}-\frac{u}{2}D_{A}\rho\right)\right]d\Omega.\label{eq:exmap}
\end{equation}
 For unit-normalized harmonics the generators $(f,Z)=(Y,0)$, $(0,V^{A})$
and $(0,U^{A})$ give, respectively, $3\mu/(16\pi G)$, $3J/(16\pi G)$
and $3E/(16\pi G)$. The exterior mass aspect in Eq.~\eqref{eq:exaspects}
has twice the coefficient of the outgoing part of the regular standing
wave in Eq.~\eqref{eq:regmap}. Their cylinder stresses distinguish
the two solutions even at fixed $\ell$. The exterior density has
$|\omega|\leq\ell$, whereas the regular density has $|\omega|=2n+\ell+1$.
The exterior transverse current scales as $L^{-2}$ and that of the
regular magnetic packet is of order unity on its first passage.

For the exterior mass quadrupole, two complete null lines in the same
flat boundary patch suffice to test the averaged null energy condition.
In Cartesian embedding coordinates $(X_{1},X_{2},X_{3})$ on the unit
sphere, take the unnormalized harmonic $Y=X^{2}_{1}-X^{2}_{2}$ and
set $a(t)=\mu P_{2}(\sin t)/L$. Choose rays crossing the north pole
at $t=\pi/2$ with spatial tangents along the $X_{1}$ and $X_{2}$
axes. On either ray write $s=t-\pi/2$ and let $K^{i}=dx^{i}/ds$
be its cylinder tangent. Then $Y=\sigma\sin^{2}s$, with $\sigma=+1$
on the first ray and $-1$ on the second. Contracting Eq.~\eqref{eq:ward}
with $K^{i}K^{j}$ and applying the weight from Eq.~\eqref{eq:modeanec}
gives 
\begin{equation}
\int^{\pi/2}_{-\pi/2}ds\,\cos^{3}s\,\tau_{ij}K^{i}K^{j}=\sigma\frac{\mu}{L}\int^{\pi/2}_{-\pi/2}ds\,\cos^{3}s\left(\frac{15}{4}\sin^{2}s-\frac{35}{8}\sin^{4}s\right)=\sigma\frac{\mu}{2L}.\label{eq:exterioranec}
\end{equation}
 The physical stress and the flat affine normalization each supply
a positive factor. For either sign of a nonzero $\mu$ one line has
negative averaged null energy.

For every pure exterior multipole with $\ell\geq2$, the highest temporal
frequency in Eq.~\eqref{eq:exsource} is $\omega=\ell$ in the scalar
sector (also for its time derivative) and $\omega=\ell-1$ in the
axial sector. Rotate the harmonic so that the component of azimuthal
order $m=\omega$ is nonzero in the equatorial ray frame. This component
has constant phase along the ray. The scalar and axial contraction
factors $A_{S}(\omega,m)$ and $A_{V}(\omega,m)$ of Eq.~\eqref{eq:anecweights}
then give 
\begin{equation}
A_{S}(\ell,\ell)=\frac{3}{(\ell+1)(\ell+2)},\qquad A_{V}(\ell-1,\ell-1)=\frac{6}{\ell+2}.\label{eq:exteriorweights}
\end{equation}
 Varying the midpoint time and longitude isolates this nonzero coefficient.
At a time with a nonzero response the mean over rotations vanishes,
since the harmonic has no monopole. The two signs therefore both occur.

The negative linear term dominates higher orders at sufficiently small
amplitude. The prescribed stress therefore cannot be the leading perturbation
of an ordinary CFT state about the vacuum. Positive-mass Schwarzschild--AdS
illustrates a limit of this test. Its boundary null averages are positive
despite the singularity behind its horizon. For the pure higher multipoles,
a negative null average at the boundary detects the branch that diverges
at the center in Eq.~\eqref{eq:exmaster}.

\section{The impulsive singularity of the Lowe--Ramirez shock\label{app:shock}}

The exact Lowe--Ramirez solution \citep{lr} violates the boundary
averaged null energy condition even on null lines that avoid the angular
defects. Its bulk singularity on a regular portion of the wavefront
is an impulse in the Weyl curvature. Let $z$ be a complex stereographic
coordinate on the sphere and $\bar{z}$ its conjugate. A holomorphic
map $h(z)$ joins the two sides of a null cone on each regular chart.
This is a local superrotation in the Barnich--Troessaert sense \citep{bt,sz}.
Its Schwarzian derivative is $F(z)=\{h,z\}=h'''/h'-\tfrac{3}{2}(h''/h')^{2}$,
with primes denoting $z$ derivatives. If the map extends to a smooth
conformal diffeomorphism of the whole sphere, it is Möbius and $F$
vanishes. In the dimensionless null coordinates $u_{K},v_{K}$ of
Ref.~\citep{lr}, the de Sitter boundary time is $t_{\mathrm{dS}}=\log(-v_{K}/u_{K})$.
For a nontrivial shock a Dirac delta $\delta(t_{\mathrm{dS}})$ localizes
the boundary stress at $t_{\mathrm{dS}}=0$. The only nonzero components
on a regular chart form a complex conjugate pair, 
\begin{equation}
\langle T_{zz}\rangle=-\frac{2L^{2}}{\pi G}F(z)\,\delta(t_{\mathrm{dS}}),\qquad\langle T_{\bar{z}\bar{z}}\rangle=\overline{\langle T_{zz}\rangle}.\label{eq:shock}
\end{equation}
 Choose a complete flat boundary null line whose midpoint lies on
the defect slice at a regular point $z_{*}$ with $F(z_{*})\ne0$.
It crosses the slice once, transversely. Let $K$ be its tangent there
and $K^{z}$ the complex angular component. Equation~\eqref{eq:shock}
gives a line integral proportional to $-\mathrm{Re}[F(z_{*})(K^{z})^{2}]$,
with a positive factor from the delta function, conformal weight and
affine normalization \citep{cylanec}. A quarter turn of the spatial
tangent at the same event sends $K^{z}$ to $iK^{z}$. The two directions
can therefore be chosen to give opposite, nonzero averages while avoiding
the punctures. The negative value obstructs any limit of ordinary
CFT states in which these complete-line averages converge. Lowe and
Ramirez proposed a spacelike defect insertion to account for this
stress \citep{lr}.

The original flat region of Ref.~\citep{lr} lies between the shells.
In that region the round-frame shear is time independent and the shear-corrected
angular aspect on a regular chart is $\widehat{N}_{A}=-D_{A}(C_{BC}C^{BC})/16$
\citep{cfr}. To retain the outgoing shock, introduce the rescaled
null coordinates $U=L(u_{K}+1)$ and $V=L(v_{K}+1)$ and take $L\to\infty$
at fixed $U,V,F$. The shock now lies at retarded time $U=0$. With
$U_{+}=\max(U,0)$, the shear is $C_{zz}=-4U_{+}F$. The shear is
continuous and its second derivative is $\partial^{2}_{U}C_{zz}=-4F(z)\delta(U)$.
Away from the vertex and angular defects, the geometry is locally
flat on either side, and a transverse crossing gives a finite integrated
tidal impulse. The corresponding AdS wave joins locally AdS regions
across the same kind of curvature impulse \citep{lr,podolsky}.

Integrating the defect stress over boundary time gives $t^{{\rm def}}_{zz}=\int dt_{\mathrm{dS}}\,\langle T_{zz}\rangle$.
For a closed contour $\Gamma$ lying in a regular chart and a local
holomorphic generator $Y(z)\partial_{z}$, define its contour moment
by $D_{\Gamma}[Y]=(2\pi i)^{-1}\oint_{\Gamma}Y(z)t^{{\rm def}}_{zz}\,dz$.
Write $[X]=X(0^{+})-X(0^{-})$ for the jump across the outgoing shock
and $\mathcal{P}$ for minus the jump in the news component $\partial_{U}C_{zz}$.
The boundary contour measures a moment of this impulse, 
\begin{equation}
\frac{D_{\Gamma}[Y]}{L^{2}}=-\frac{1}{2\pi G}\frac{1}{2\pi i}\oint_{\Gamma}Y(z)\mathcal{P}(z)\,dz,\qquad\mathcal{P}=-[\partial_{U}C_{zz}]=4F.\label{eq:lrcontour}
\end{equation}
 For the corresponding real generator, the angular vector field $Y^{A}$
has components $Y^{z}=Y(z)$ and $Y^{\bar{z}}=\overline{Y(z)}$. Excise
disks of angular radius $\epsilon$ about the defects and call the
remaining surface $S_{\epsilon}$. In the initial round Bondi frame
the charge $Q^{(\epsilon)}[0,Y]$ on this surface is quadratic in
the impulse, 
\begin{equation}
Q^{(\epsilon)}[0,Y](U)=\frac{U^{2}_{+}}{16\pi G}\int_{S_{\epsilon}}Y^{A}D_{A}\!\left[(1+z\bar{z})^{4}|F|^{2}\right]d\Omega.\label{eq:lrfrontcharge}
\end{equation}
 Identifying the contour with a Hamiltonian on the punctured sphere
would require a prescription for the symplectic flux at the excised
circles and across the shock. Thus the same $F(z)$ that fixes the
finite tidal impulse on a regular portion of the cone determines which
null lines through the boundary defect have negative averaged energy.

The shock and the regular waves provide different tests of the angular
symmetry. The defect contour probes local conformal transformations
of the type used in celestial CFT, where the holomorphic and antiholomorphic
Virasoro generators act on supertranslations \citep{bt,celestialstress,radiation}.
Only the Lorentz generators in this local conformal algebra extend
smoothly over the sphere. The magnetic quadrupole in Eq.~\eqref{eq:worked}
carries a finite charge for a smooth vector field that fails the conformal
Killing equation. For regular radiative states, this favors the smooth
algebra $\mathrm{Vect}(S^{2})\ltimes\mathfrak{s}$. Its generators
close without a central extension on the classical phase space constructed
by Campiglia and Peraza \citep{cp}. We propose the same algebra for
the quantum theory of this sector. Testing whether a central term
arises upon quantization requires computing the commutator of two
charges.

\bibliographystyle{utcaps}
\bibliography{flat_space_refs}

\end{document}